%% file: main.tex
\documentclass[letterpaper,twocolumn,10pt]{article}
\usepackage[twoside=true, head=13pt,
     paperwidth=8.5in, paperheight=11in,
     includeheadfoot=false, columnsep=2pc,
     top=1in, bottom=1in, inner=0.75in, outer=0.75in,
     marginparwidth=2pc,heightrounded]{geometry}

\usepackage{graphicx}
\usepackage[tt=false, type1=true]{libertine}
\usepackage{mathptmx}
\usepackage{amssymb}
\usepackage[varqu]{zi4}
\usepackage[T1]{fontenc}
\usepackage{enumitem}
\usepackage[font={footnotesize},labelfont={footnotesize,bf},textfont={footnotesize,it}]{caption}
\usepackage{xurl}
\usepackage[compact, small]{titlesec}

\usepackage{tikz}
\usepackage{amsmath}
\usepackage{subcaption}

\usepackage{booktabs}
\usepackage{multirow}
\usepackage{tabularx, makecell}

\usepackage{outlines}
\usepackage{xspace}

\usepackage{placeins}
\usepackage{float}

\newcommand{\paragrapha}[1]{\vspace{0.01in}\noindent{\bf #1}}

\begin{document}

\date{}

\def\sys{MeshTrek\xspace}
\def\batchwait{stream wait\xspace}
\def\epollwait{I/O wait\xspace}

\def\parsestage{protocol parsing\xspace}
\def\filterstage{network filters\xspace}
\def\syscallstage{system call execution\xspace}

\def\fdcount{I/O batch size\xspace}
\def\streamcount{stream batch size\xspace}

\title{Why Are Service Meshes Slow?}

\author{
{\rm Ziyun Song}\\
Brown University
\and
{\rm Ethan Park}\\
Brown University
\and
{\rm Julie Chung}\\
Brown University
\and
{\rm Yizheng Xie}\\
Brown University
\and
{\rm Akshay Narayan}\\
Brown University
\and
{\rm Deepti Raghavan}\\
Brown University
\and
{\rm Nikos Vasilakis}\\
Brown University
} 

\maketitle

\begin{abstract}
Service meshes introduce performance overheads, but existing measurement approaches cannot fully explain this overhead's source. 
This has resulted in a vast menu of service mesh optimizations for operators to consider.
This paper takes a measurement-first approach to this problem. 
We develop \sys, an eBPF-based measurement tool for service proxies, and use it to measure a previously unreported source of service proxy overhead: wait time, which is a specific instance of head-of-line blocking.
The results in this paper show that wait time can account for up to $88\%$ of service mesh latency overhead in the tail and $55\%$ in the median, and vary significantly with workload and system configuration. 
Informed by this instrumentation, we develop simple mitigations such as a one-line patch to Envoy that reduces median latency by $20\%$.
More broadly, \sys provides insights to operators considering which service mesh optimizations to deploy.
\end{abstract}

\section{Introduction}\label{s:intro}
Application operators widely use service meshes today to interpose applications' processing with additional networking functionality such as encryption, load balancing, rate limiting, or logging~\cite{service-fabric, service-router, uber-service-mesh, netflix-service-mesh, google-service-mesh}.
Operators most commonly deploy service mesh policies with service proxies, which intercept applications' HTTP messages, apply relevant policies (known as \emph{filters}), and forward them.

While the community has reached a consensus that service meshes introduce overheads, there is no consensus on the most appropriate mitigations, which indicates a deeper lack of consensus on where the overheads come from. 
Recent proposals include 
offloading functionality to the kernel with eBPF~\cite{cilium, l7fp},
offloading service mesh functionality to hardware~\cite{qingniao}, and co-locating the service proxy with the application in the same userspace process~\cite{pegasus}.
Consul~\cite{consul} and Linkerd~\cite{linkerd} offers a lighter-weight service proxy implementation with fewer features than Envoy~\cite{envoy}, 
while Service Router~\cite{service-router} and similar proposals~\cite{google_proxyless_grpc} remove the proxy entirely in favor of integrating policy enforcement into the application directly.
Finally, Ambient Mesh~\cite{ambient-mesh} and Canal Mesh~\cite{canal-mesh} propose moving the service mesh's network topology away from a sidecar model (e.g., one service proxy per Kubernetes pod) to a more centralized model.

Each mitigation strategy optimizes one part of service mesh overhead, without contextualizing its fraction of the total overhead.
For example, offloading service mesh policies to hardware or eBPF, or alternately embedding filter implementation in the application binary embeds an assumption that HTTP parsing, serialization, and deserialization dominate overheads.
Similarly, modifying the service mesh's network topology prioritizes container orchestration and resource allocation concerns.
Fusing applications into the same address space prioritizes minimizing communication costs between the application and the sidecar.

Rather than motivate any one solution, this paper takes a step back and measures where service mesh \emph{latency} overheads come from, on a \emph{per-request} basis.
Request-level tracing offers two advantages to operators: the ability to analyze overheads within particular requests (e.g., the 99th percentile of requests by latency), a way to account for the fraction of each component's overhead within the total overhead.
This allows operators to understand how service mesh components affect end-to-end application latency and focus their optimization efforts.

To measure service mesh overheads, this paper presents \sys, which tracks overheads on a \emph{per-request basis} using
eBPF to correlate user-space proxy events with kernel I/O events across the lifetime of individual requests. 
Previous measurement systems only report aggregated function-level measurements within service mesh~\cite{meshinsight, meshmark}, or fail to divide service mesh processing into its constituent pieces and only report total mesh overhead~\cite{deepflow}.
By reconstructing request timelines, it is possible to uncover unknown overhead related to scheduling.

Using \sys, we identify and characterize a previously unreported source of service mesh latency, which we call \emph{wait time}.
Wait time is an instance of head-of-line blocking that occurs because of how the service proxy schedules processing for batches of requests.
We find that, in many cases, wait time is the dominant source of overhead: our measurements reveal that even at low load, service mesh processing can increase latency by $2-3\times$, and wait time constitutes $55\%$ of this overhead for median requests, rising to $88\%$ of this overhead for requests in the tail (\S\ref{s:rq1}).
While past service mesh measurement studies focus on header parsing and filter execution, we show that measuring wait time offers more clarity into where requests spend time.

In summary, this paper makes the following contributions:
\begin{itemize}[nosep]
    \item A new measurement system for service mesh, \sys, which tracks service mesh processing on a per-request basis.
    \item The observation of an unreported source of latency overhead, called wait time, which is caused by how the service proxy runtime schedules service mesh processing across batches of request.
    \item A measurement study that shows how offered load, resource allocation and, mesh configuration (e.g., filters) affect the composition of service mesh overhead.
\end{itemize}

Overall, we find that service mesh overhead depends not only on the processing cost of individual processing components (e.g., filter processing) but also on runtime scheduling and system state.
(\S\ref{s:background}) gives background on how service proxies process requests, including prior service mesh measurement efforts (\S\ref{s:related}).
\S\ref{s:wait-time} defines wait time.
(\S\ref{s:meshtrek}) describes \sys's implementation and evaluates its overheads.
(\S\ref{s:rq1}--\S\ref{s:rq4}) contain 
measurement results gathered using \sys, which dig into why wait time occurs and how wait time increases across different settings.
Finally, \S\ref{s:mitigation} discusses simple strategies that can mitigate wait time overhead.

\section{Service Mesh Processing}\label{s:background}

\begin{figure}[t]
    \centering
    \includegraphics[width=\linewidth]{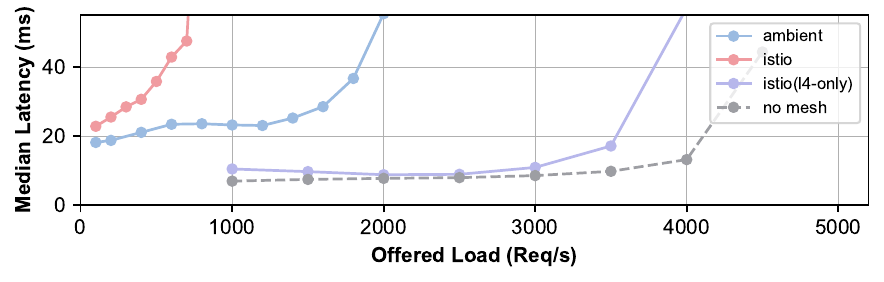}
    \caption{Median request latency on Hotel Reservation with different type of service meshes.}
    \label{fig:e2e}
\end{figure}

Service mesh adds significant overhead to microservice applications.
Figure~\ref{fig:e2e} presents an end-to-end throughput-latency measurement of the Hotel Reservation microservice~\cite{deathstarbench} deployed with and without service mesh, on 5 machines.
\S\ref{s:expsetup} details the experimental setup.



The experiment covers three service mesh configurations, varying the number of proxies per pod, whether filters are performed on the request and response path, and the type of filter (L7 vs. L4 only).
The left-most Istio~\cite{istio} line has the highest latency (2$\times$ higher median latency than no mesh) and the lowest achieved load, because it performs service mesh processing on both the inbound and outbound traffic paths.
Ambient Mesh~\cite{ambient-mesh} performs next best, as it applies L7 filtering only to inbound traffic, rather than to both inbound and outbound traffic.
Finally, Istio deployed with L4 filters only performs closest to the no mesh configuration.


The amount of processing work each service mesh configuration does partially explains the performance trends in Figure~\ref{fig:e2e}.
For example, executing any L7 filter requires parsing HTTP headers, but L4 filters do not require this. Accordingly,  Istio L4-only has the least overhead.
However, looking at end-to-end latency overhead does not tell us \emph{why} service mesh adds overhead, and whether the amount of processing work is the only reason overhead increases across different configurations.
The rest of the paper thus answers the following question: for a single request, what constitutes service mesh latency overhead?

\subsection{Lifetime of a Request}
This section gives background on the lifetime of a request as it goes through service mesh processing ~\cite{envoyprocess}.
This paper uses the term ``service proxy'' to refer to dataplane elements that perform service mesh processing (e.g., applying any necessary filters).
Istio~\cite{istio}, Ambient Mesh~\cite{ambient-mesh} and Cilium~\cite{cilium} (for L7 filters) all use Envoy~\cite{envoy} as the underlying service proxy.
We consider Linkerd, an alternate service proxy implementation, in \S\ref{s:rq2}.
Meanwhile, this paper uses ``service mesh'' to refer to control plane elements, including the configuration, the type of filters applied and the topology of the service proxies in relation to the application.
\begin{figure}[t]
    \centering
    \includegraphics[width=\linewidth]{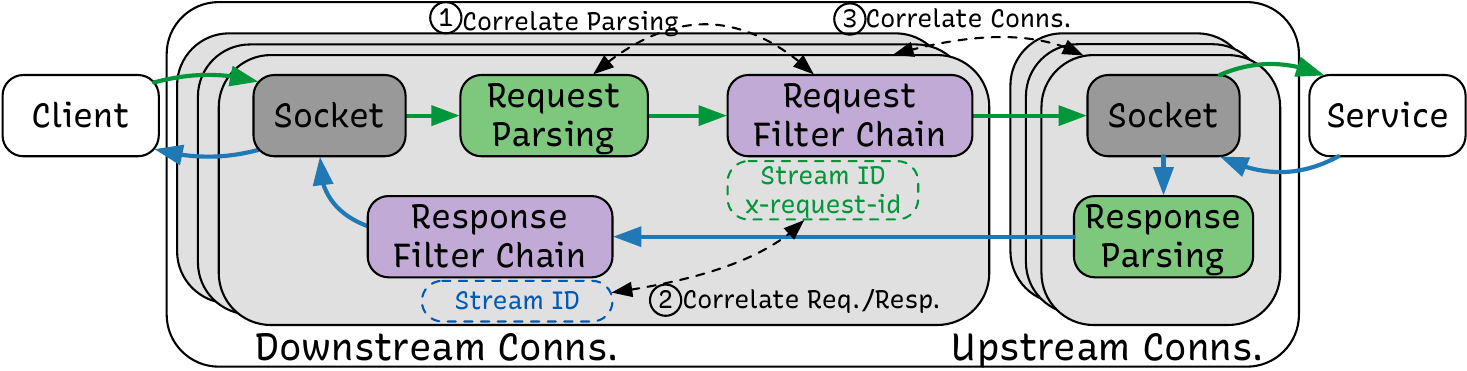}
    \caption{Schematic of proxy's connection handling. \sys correlates these stages with individual requests (\S\ref{s:meshtrek}).}
    \label{fig:envoy-detail}
\end{figure}

Figure~\ref{fig:envoy-detail} overviews the processing stages when the service proxy executes L7 request and response filters (e.g., equivalent to the left-most line in Figure~\ref{fig:e2e}), when protocol encoding and decoding is necessary.
The service proxy interposes on connections between a downstream client service making an RPC request and an upstream server service.
The proxy accepts connections from downstream clients and assigns each connection to a worker (downstream connections).
The proxy monitors downstream connections using an event-driven I/O mechanism (i.e., \texttt{epoll}) and processes incoming data as it becomes available.

When a downstream connection becomes readable, the proxy reads the incoming bytes and decodes protocol-level request data in the ``Request Parsing'' stage, such as the HTTP header and body data (green arrows, top of Figure~\ref{fig:envoy-detail}).
The proxy then applies a set of network function filters to the request (``Request Filter Chain'').
For example, the Open Policy Agent (OPA)~\cite{opa} filter sends request information, such as its identity, path, and method, to a remote OPA server, which
evaluates configured authorization rules and returns whether the request should be allowed.

Once the request completes the filter chain, the proxy determines the upstream service and endpoint according to its routing and load balancing configuration.
The proxy either reuses an existing connection or establishes a new upstream connection to this endpoint.
The proxy finally re-encodes the L7-level request into raw bytes and writes the resulting bytes to the upstream connection.
Responses from the upstream service follow a corresponding reverse path (blue arrows, bottom of Figure~\ref{fig:envoy-detail}).
The proxy reads and decodes data out of the upstream connection, applies response-side filters, and writes the response back to the downstream connection.





\subsection{Related Work}\label{s:related}
Prior work has developed a range of tracing systems for microservice applications~\cite{jaeger, dapper, xtrace, magpie, traceupscaler, 3milebench}, including systems that target service mesh observability. However, existing tools provide only partial visibility into Service Mesh latency; they can neither account for service mesh processing latency on a per-request basis, nor cover the complete lifetime of a request inside the proxy. 

\paragrapha{MeshInsight.}
MeshInsight~\cite{meshinsight} uses BCC's funclatency\cite{bcc} to measure the execution time of selected functions in the Envoy sidecar. 
It reports the average time spent in several proxy operations, such as reading, writing, parsing, notification, and network filter processing.
While MeshInsight's aggregate instrumentation serves its intended purpose of helping optimize service mesh configurations,
since it reports aggregated function-level metrics instead of per-request traces, users cannot connect the reported average time to a specific request. 
Therefore, it cannot explain why one request has much higher latency than another. 
Similarly, while MeshInsight measures the execution time of selected proxy functions, requests do not spend all its time executing these functions and also spend time between two processing events. 
For example, network data may already be ready but the proxy worker might not have read it, or a request may have finished parsing but the worker might not have executed its filter chain.  

\paragrapha{DeepFlow.}
DeepFlow~\cite{deepflow} provides request tracing for microservice applications without modifying the application using eBPF hooks in the kernel's TCP stack. 
It records when a request enters and leaves the application and the Service Mesh. 
Based on these timestamps, users can estimate how much time a request spends in each of the application and in the Service Mesh.
So, while DeepFlow provides request-level tracing, it treats the Service Mesh as one processing block. 
It does not show how latency is divided among the internal processing stages of the proxy.

Both MeshInsight and DeepFlow cannot accurately measure HTTP/2 applications.
HTTP/2 allows multiple request streams to share one long-lived TCP connection, so the instrumentation cannot use the TCP connection to identify requests. 
Tracing tools must instead distinguish different HTTP/2 streams on the same connection.
It is difficult to retrieve this information with network-level tracing (as DeepFlow uses), since HTTP/2 streams are usually encrypted.

Overall, past instrumentation systems' limitations leave sources of service mesh overhead unexplained.
These limitations make it difficult to characterize service mesh overheads, which frustrates efforts to optimize service mesh processing latency.


\section{Wait Time in Service Proxies} 
\label{s:wait-time}

Previous work decomposes service mesh latency into component-level processing stages, each of which identifies time during which the service proxy is actively processing a request (e.g., the time spent on \parsestage, \filterstage, and \syscallstage such as \texttt{read} and \texttt{write}).
However, we identify a previously unreported source of latency in service meshes, which is a form of head-of-line blocking.
When multiple events (e.g., requests or responses to process) arrive at a proxy in a batch, some events that are ready to be processed cannot be handled immediately because of the proxy's scheduling policy and processing implementation, or because the worker responsible for them is busy processing other work. These events must therefore wait for earlier work to complete.

We thus refer to the latency introduced by this waiting as \emph{wait time}. 
Wait time is not an active processing stage in the proxy. Instead, it occurs between two processing stages and must be calculated by measuring the intervals between adjacent stages. 
Prior measurement studies do not report wait time because they conflate it with adjacent active processing stages (e.g., header parsing).
Note that MeshInsight~\cite{meshinsight} reports a processing component called "Notification", defined as the time spent blocking until a socket event notification.
This differs from \sys's wait time in both measurement strategy and semantics. MeshInsight measures time spent in the execution of a selected function, whereas \sys measures intervals between defined stages. In particular, after an I/O event becomes ready but before the proxy begins processing that event, no relevant function is executing. \sys captures this interval as wait time, while function-level measurement does not. 

We observed two types of wait time:

\paragrapha{Stream Wait.} HTTP/2 supports connection multiplexing, allowing multiple requests to be processed in a single connection. In Envoy, multiple requests received in a single read operation are processed sequentially by the same worker. 
For example, if requests $R_1$, $R_2$, and $R_3$ are decoded from the same read operation, Envoy parses and applies filters to $R_1$ before processing $R_2$ and $R_3$. 
As a result, one request can be delayed by the processing of other requests in the same batch. 
We further observe that completing request processing does not trigger an upstream write immediately. 
An early request such as $R_1$ may finish parsing and filter execution, but its upstream write can remain pending until Envoy finishes processing the remaining requests in the same batch and flushes the pending writes. 
Therefore, a request may remain in the proxy even after its active processing completes.
        
    
        
        
\paragrapha{I/O Wait.} Waiting also happens when multiple I/O events arrive at the same time. In Envoy, file descriptors corresponding to sockets assigned to the same worker might become ready and be returned by \texttt{epoll\_wait} at the same time, in which case the worker must process their I/O callbacks sequentially.



\section{\sys} \label{s:meshtrek}
\sys is a measurement system for service proxies which allows operators to decompose the overhead a service mesh adds to an application.
\sys fulfills three goals:
\begin{itemize}[nosep]
\item Measuring individual request lifetimes instead of aggregating metrics of selected functions. This requires correctly correlating processing events belonging to the same request.
\item Recording the start and end timestamp of each stage across kernel and user-space processing.
\item Supporting low overhead: the measurement tool should not itself perturb the latencies it measures.
\end{itemize}

\sys reports decomposes service mesh overhead into the following components: (1) filter, (2) parse, (3) \batchwait, (4) \epollwait, and (5) syscall read/write.
Previous studies do not report \batchwait or \epollwait, but do report the other components.
Filter refers to time spent performing L7 policies on the request and response path.
Unless specified, we do not configure any additional specific filters beyond the proxy's default filter chain.
Parse refers to time spent on HTTP encoding/decoding.
Syscall read/write refers to the time spent waiting for a read or write system call to the upstream or downstream connection to complete.

\paragrapha{Correlating processing events.} 
eBPF enables tracing across user space and the kernel, allowing \sys to observe and correlate processing events belonging to the same request~\cite{deepflow, eInfer, proinfer}. Using eBPF, \sys records the start and end timestamps of each processing stage with low overhead.
It captures kernel-space events such as \texttt{tcp\_sendmsg} and \texttt{tcp\_recvmsg} with kprobes, and uses uprobes to mark the boundaries of stages such as \parsestage and \filterstage inside the proxy.
Table~\ref{tab:meshtrek-hookpoints} in \S\ref{a:hookpoints} summarizes the selected hook points and the metadata collected at each hook point.

However, \sys must actually correlate these stages for a single request.
This is challenging as not all processing stages have access to the same request metadata (e.g., the HTTP header).
For example, by definition, the events corresponding to reading off of the upstream or downstream connection, writing to the upstream connection, and starting HTTP request or response parsing occur before the request's HTTP header is known.
Service proxies also have different codepaths for processing the request and the response.

To correlate different events together from different hookpoints, \sys relies on extra correlation metadata, together with system-level identifiers such as file descriptors.
This extra metadata relates each TCP connection to the requests/responses it contains, relates the request processing path with the response processing path, and disambiguates different requests on the same TCP connection (for HTTP/2).

\paragrapha{Integrating \sys into service proxies.} Integrating \sys into a service proxy requires (1) ensuring that the required correlation metadata exists at the necessary codepaths (2) ensuring that the metadata is exposed at the necessary eBPF hookpoints and (3) attaching all uprobes and kprobes and re-deploying the proxy.
In practice, this effort differs for Envoy and Linkerd (which we discuss in \S\ref{s:rq2}), because Envoy maintains most of the necessary correlation metadata as state for its own logic (e.g., to manage retries on behalf of the application). We make a one-line modification to expose the identifier used during HTTP/2 parsing. Linkerd does not provide explicit identifiers that can be directly used for tracing, we make moderate source-code modification (572 LOC) to generate and maintain these identifiers. We also add small shim functions to the proxy to make these identifiers available to eBPF programs at selected hook points.
Importantly, these modifications are limited to exposing correlation metadata to the eBPF trace program; they do not alter the proxy's request-processing logic.


\subsection{Measurement Overhead}\label{s:meshtrek:partial}

We first evaluate whether \sys significantly perturbs application performance.
We run Hotel Reservation with Envoy under offered loads ranging from 100 to 800 Req/s and compare its end-to-end latency with and without tracing. 
As shown in Figure~\ref{fig:e2e}, this range covers the application from low load to near saturation. 
The full \sys implementation introduces limited overhead at low load, but increases application latency by more than 20\% under medium and high loads.
To reduce latency introduced by tracing, we  implemented several reduced versions of \sys.
Each reduced version enables only the probes required to measure one target processing stage, while retaining the entry and exit probes needed to measure the total proxy overhead of the same request.
It preserves request-level correlation and allows us to calculate the contribution of the target stage to the request's total proxy overhead.









\input{table/meshtrek-overhead}
Table~\ref{tab:probe-overhead} shows the application and service mesh latency (without tracing) and the overhead caused by tracing for the full implementation and each of the reduced implementations under low, medium and high offered load.
The reduced versions introduce less latency overhead than the full implementation. Across the evaluated versions, tracing overhead decreases as fewer probes are enabled.
However, several reduced versions still introduce non-negligible latency under high load.
This is a measurement constraint, indicating that results collected near system saturation must be interpreted carefully.



\input{figs/full-reduced-comparison}
Besides reducing tracing overhead, preserving the measured latency distribution is also important. Reducing tracing overhead is useful only if the reduced versions preserve the latency characteristics measured by the full implementation. We therefore compare the component latencies reported by the two implementations. Figure~\ref{fig:full-reduced} compares the p50 and p95 component latencies measured by the full \sys implementation and the corresponding reduced versions at 400 Req/s. Across all measured stages, the differences in p50 and p95 latency are below $10$\%, suggesting that removing unrelated probes has only a limited effect on the measured component latency and does not change the characteristics of measured stages.

Therefore, our following measurement studies investigate each latency source independently, focusing on its contribution to the total proxy overhead and the system factors that affect it.
This do not require interactions among all processing stages to be measured in the same execution.
The reduced versions therefore provide sufficient information for our research questions while causing less overhead on tracing.

Unless otherwise stated, all results in the following sections are collected using the corresponding reduced version of \sys.


\section{Measurement Setup}
\label{s:expsetup}

\S\ref{s:meshtrek} identifies wait time as a previously unreported source of service proxy latency. 
Wait time occurs when an I/O task or a request stream is ready to proceed, but the proxy cannot process it immediately because it is handling other work. Its magnitude depends on the amount of work arriving at the proxy and the proxy's ability to schedule and process that work. 
The rest of this paper discusses how significant wait time is and what system design factors cause it to vary.
The paper then concludes with a discussion of mitigations operators can apply to improve service mesh latency with minimal effort (\S\ref{s:mitigation}). 

Based on these considerations, we propose the following research questions:

\begin{itemize}[itemsep=0pt, topsep=0pt]
    \item \textbf{Impact on End-to-End Latency (\S\ref{s:rq1}):} How much of service mesh overhead is caused by wait time, and how does its contribution change with offered load?
    \item \textbf{Resource Allocation (\S\ref{s:rq3}):} How does hardware resource allocation affect wait time?
    \item \textbf{Mesh Policies (\S\ref{s:rq4}):} How does the set of policies the operator configures affect wait time?
\end{itemize}





\paragrapha{Applications.} To focus on service mesh processing specifically, we use a synthetic application with a fixed 1\,ms processing time and configurable branching call chain in \S\ref{s:rq1} and \S\ref{s:rq3}. 
We validate our findings using the Social Network and Hotel Reservation~\cite{deathstar} benchmark applications as representative HTTP/1.1 and HTTP/2 applications respectively. 

\paragrapha{Infrastructure.}    We deploy all benchmarks on m510 CloudLab~\cite{cloudlab} machines, within a single CloudLab region. 
All machines use Ubuntu 24.04 LTS with kernel 6.8.0 and Kubernetes~\cite{kubernetes} version v1.32.11. 
We use Istio version 1.26.0 with 4 Envoy workers. 
The experiments with Linkerd in \S\ref{s:mitigation} use Linkerd version 26.6.3. 
Unless otherwise specified (i.e., \S\ref{s:rq3}), we remove all Kubernetes resource restrictions to allow resource multiplexing between service mesh and application functionality. This allows both components to use the CPU capacity available on the node and avoids introducing CPU throttling as an uncontrolled source of latency.

We use \texttt{wrk2} to generate HTTP/1 requests and the \texttt{ghz} workload generator to generates gRPC requests~\cite{ghz}.
We configure the workload generator
with 16 threads and 128 persistent connections, which achieved the highest stable throughput for the synthetic application.
All experiments in this paper use Poisson arrivals; we modified \texttt{ghz} to support this.


\section{Wait Time's Effect on End-to-End Latency} \label{s:rq1}

As Figure~\ref{fig:e2e} showed, service mesh processing can substantially affect application performance.
Prior studies decompose service mesh latency into active processing stages such as \parsestage, \filterstage, and \syscallstage  After identifying wait time as an additional source of proxy overhead, we revisit this decomposition and examine how wait time interacts with the application. 

To account for the sources of this overhead using \sys, we consider HTTP/1.1 and HTTP/2 applications separately, since the choice of protocol affects request processing.
While HTTP/1.1 offers pipelining (in which a client can write multiple requests onto a connection, and the server can write responses back in the same order), Envoy does not enable pipelining by default, so we evaluate HTTP/1.1 without it.
Instead, Envoy uses a connection pool implementation with HTTP/1.1, in which each connection in a large pool contains at most one in-flight request at at time. 
HTTP/2 offers multiplexing: a client can open multiple independent streams on a single connection, and send independent requests over each one. Envoy uses HTTP/2 multiplexing with a small number of connections by default.
\footnote{HTTP/3 support in Envoy remains in development, and thus it is not currently in common use.}

%
\input{figs/synthetic-e2e-fig}
Figure~\ref{fig:synthetic-e2e} reports the end-to-end median (p50) and tail (p99) latency of the synthetic application under increasing offered load, and compares HTTP/1.1 and HTTP/2 versions of the application with and without Istio. 
We identify a saturation point at which the p50 latency rises above 10ms or p99 latency rises above 50ms.
Under this definition, the HTTP/1.1 configuration achieves 7,000~Req/s, while the HTTP/2 configuration achieves 6,000~Req/s.
After enabling Istio, both configurations saturate at substantially lower offered loads. 
The HTTP/1.1 configuration begins to saturate at approximately 2,000~Req/s, corresponding to a reduction of 71\% in its maximum sustainable offered load. The HTTP/2 configuration begins to saturate at approximately 800~Req/s, corresponding to a reduction of 86.7\%. 

Additionally, we observe a similar performance degradation in request latency. At an offered load of 500~Req/s, enabling Istio increases the median latency to 2.17$\times$ the no-mesh baseline for HTTP/1.1 and to 3.00$\times$ the baseline for HTTP/2. At 1,000~Req/s, Istio increases the HTTP/1.1 median latency to 2.54$\times$ the baseline, while the HTTP/2 configuration can no longer sustain the offered load.

\subsection{HTTP/1.1 Application}\label{s:rq1:http11}
\input{figs/synthetic-http-load-fig}
We first examine the HTTP/1.1 configuration. 
Figure~\ref{fig:synthetic-http-load-comp-latency} breaks down the service mesh overhead into the proxy processing stages measured by \sys. 
As the offered load increases, 
requests' absolute time spent on protocol parsing, network filters, and system calls
\footnote{Since Envoy does not use HTTP/1.1 pipelining, each connection can contain only one inflight request at a time, so \batchwait does not occur.}
remains stable, whereas \epollwait gradually increases. 
This result indicates that the increasing proxy overhead does not primarily come from active processing of service mesh filters. 
Instead, requests spend more time waiting for the worker become available from processing other ready I/O events.

\input{figs/synthetic-fraction}
To illustrate how the dominant source of overhead changes with load, Figure~\ref{fig:synthetic-http-overhead-ratio} reports the fraction of total service mesh overhead contributed by each stage. 
At low offered loads around $500$~Req/s, \filterstage is the largest individual component, accounting for approximately 34.1\% of the total overhead, while \epollwait accounts for approximately 30.3\%. 
However, as the offered load increases, the relative contributions of \parsestage and \filterstage decrease because their absolute latencies remain largely unchanged. 
In contrast, \epollwait grows and becomes the dominant component. At an offered load of 2,000~Req/s, \epollwait accounts for approximately 60.2\% of the total proxy overhead, while \filterstage accounts for approximately 17.5\%, \parsestage and \syscallstage remain around 10\%.

Recall that \S\ref{s:wait-time} defines \epollwait as the interval during which an I/O event is ready but its corresponding callback has not yet been executed because the Envoy worker is processing other ready events. 
While it is difficult to determine exactly how many other ready events are processed before the I/O event associated with a target request, by instrumenting the return value of \texttt{epoll\_wait}, \sys can record the size of the ready-event batch containing the target event. 
For each request, we average the batch sizes observed across its associated I/O events and refer to the resulting metric as the average \emph{\fdcount}. 
Although this metric does not directly measure how many events delay the target request, it provides an indirect indication of the density of ready I/O events the Envoy worker observes.
Figure~\ref{fig:synthetic-fd-stream-count} shows that the average \fdcount increases with offered load and follows the same trend as \epollwait. This association indicates that \epollwait is determined by the number of ready I/O events in the proxy rather than the proxy's processing itself.

\subsection{HTTP/2 Application}\label{s:rq1:http2}
We next examine the HTTP/2 configuration. 
With HTTP/2, when one socket read contains data from multiple requests' streams, the Envoy worker processes these streams sequentially. 
A request may therefore wait while the worker processes other streams obtained from the same read operation. 
\sys records the beginning and end of each processing stage for an individual request, allowing it to measure the \batchwait introduced by this sequential stream processing. 
HTTP/2 requests can also experience \epollwait while the worker processes other ready I/O events.

Figure~\ref{fig:synthetic-grpc-overhead-ratio} reveals a different source of load-dependent overhead from the HTTP/1.1 application. Although \filterstage is the largest component at low offered loads around 200~Req/s, accounting for approximately 39.2\% of the total proxy overhead, its contribution decreases as offered load increases. Meanwhile, \batchwait grows rapidly and eventually accounts for as much as 50.4\% of the overhead at $700$~Req/s. In contrast, \epollwait remains relatively stable at approximately 20.8\%.
\input{figs/synthetic-grpc-load-fig}
Figure~\ref{fig:synthetic-grpc-load-comp-latency} presents the corresponding latency decomposition. 
Similar to the results in \S\ref{s:rq1:http11}, the absolute time spent on \parsestage, \filterstage, and \syscallstage remains relatively stable. 
The \epollwait component increases only slightly with offered load, whereas \batchwait increases substantially.

This difference is associated with HTTP/2 stream multiplexing. For each socket read callback. we use \sys to record the number of in-flight streams observed on the Envoy connection which handles the request. We average these values across all associated connections and refer to this metric as the average \emph{\streamcount}. 
Figure~\ref{fig:synthetic-stream-count} reports both \fdcount and \streamcount. As the offered load increases, \fdcount grows only slightly, whereas \streamcount increases substantially. 
The growth in \streamcount is also consistent with the observed increase in \batchwait.
This pattern is consistent with HTTP/2 multiplexing: the proxy handles more concurrent requests on a smaller number of connections, and the overhead source shifts accordingly. 

\subsection{Wait Time in Median and Tail Requests}
\input{table/wait-time-contribution}

The preceding results show that wait time increases with offered load, but they do not directly show how it contributes to median and tail requests.
Since \sys can attribute latency composition on a per-request level, we therefore examine the latency decomposition of requests near the p50 and p99 end-to-end latency. 
We select 500~Req/s because both protocol configurations can sustain this moderate offered load. For each protocol, we group requests whose end-to-end latencies fall within a narrow percentile range around p50 and p99. We then report 
the fraction of total proxy overhead wait time contributes 
within each group.

Table~\ref{tab:wait-percentile-decomposition} presents the results. For HTTP/1.1 requests near the median latency, \epollwait accounts for approximately 28.8\% of the total proxy overhead. For HTTP/2 requests near the median latency, \epollwait and \batchwait together account for approximately 55.4\%.
Wait time contributes an even larger fraction of the overhead of tail requests. For HTTP/1.1 requests near the p99 latency, \epollwait accounts for approximately 60.6\% of proxy overhead. For HTTP/2 requests near the p99 latency, \epollwait and \batchwait together account for approximately 88.3\%. 
These results show that high tail latency is not primarily caused by unusually expensive active processing. Instead, tail requests spend significantly more time waiting while the proxy worker processes other streams or other ready I/O events.


    

\subsection{Takeaways}
We draw three conclusions from these measurements:
\begin{enumerate}[itemsep=0pt, topsep=0pt, leftmargin=1em]
    \item \textbf{Active proxy processing stages, including protocol parsing and network filter execution, remain constant with varying offered load.} Instead, the growing overhead comes from wait time, which becomes the dominant overhead source at moderate and high offered loads.
    This finding refines results from previous service mesh measurement studies, which both 
    did not distinguish \batchwait from protocol parsing time 
    and 
    did not capture \epollwait, which comes from the interval between I/O readiness and the execution of the corresponding callback. 
    \item \textbf{Wait time substantially affects tail requests.} Compared with median requests, requests near the p99 latency spend a larger fraction of their proxy overhead in \epollwait and \batchwait.
    \item \textbf{The application protocol changes how wait time arises.}
    Without a service mesh, the HTTP/1.1 and HTTP/2 configurations show comparable performance, but the HTTP/2 application experiences a larger performance degradation with service mesh processing added. 
    Under HTTP/1.1, requests mainly experience \epollwait while the Envoy worker processes other ready I/O events. HTTP/2 introduces \batchwait as an additional source of wait time. 
    Our results suggest that under some conditions, \batchwait can have a greater impact on application performance than \epollwait. This further shows that application protocol can influence the overhead introduced by service mesh proxies.
\end{enumerate}

We further validate our findings using Social Network and Hotel Reservation applications. We include the complete results in Appendix~\ref{a:hotel-results} and ~\ref{a:social-results}.

\section{Resource Allocation} \label{s:rq3}

Operators commonly deploy service mesh proxies as sidecar containers in Kubernetes pods.
However, service mesh resources represent additional infrastructure cost beyond the application itself. 
Operators therefore want to allocate as few CPU resources as possible without degrading application performance. 
As a result operators often configure CPU limits to control the  proxies' CPU use, or change the service mesh topology to concentrate proxies.
We explore both of these design choices in this section.

\subsection{CPU Allocation and Throttling}
We evaluate CPU allocation using the same synthetic application and the HTTP/1.1 and HTTP/2 configurations described in \S\ref{s:rq1}. We allocate sufficient CPU resources to the application containers so that application processing does not become the bottleneck. 
We compare a baseline without any CPU limitations with a configuration in which both the Kubernetes CPU \texttt{request} and \texttt{limit} of each Envoy sidecar are set to one CPU unit.\footnote{Kubernetes's container scheduler uses the \texttt{request} value to schedule containers onto nodes, and throttles containers' CPU use if they exceed \texttt{limit}.} 


End-to-end latency measurement shows that both protocol configurations are sensitive to the CPU resources allocated to the sidecar. 
For HTTP/1.1, limiting each sidecar to one CPU unit reduces the maximum sustainable offered load from approximately 2,000~Req/s to 600~Req/s, corresponding to a reduction of approximately 70\%. 
For HTTP/2, the sustainable offered load decreases from approximately 800~Req/s to 600~Req/s, corresponding to a reduction of approximately 25\%. 
Under the one-CPU configuration, the two protocols reach a similar throughput limit, suggesting that the CPU capacity of the proxy becomes a common system bottleneck.

\input{figs/synthetic-resource-fig}
We next examine the two configurations at an offered load of 600~Req/s. This is the highest offered load that both configurations can sustain. To reduce \sys's overhead, we omit processing stages whose latencies remain largely unchanged under resource restrictions as described earlier in \S\ref{s:meshtrek:partial}. 
We additionally report \fdcount and \streamcount to help explain the observed changes in \epollwait and \batchwait, respectively, as discussed in \S\ref{s:rq1}. 
Figure~\ref{fig:synthetic-http-resource} reports the HTTP/1.1 results. Limiting the sidecar to one CPU unit significantly increases the distributions of \epollwait, total proxy overhead, and end-to-end request latency. 
The increase is particularly large at the tail, corresponding to a high \fdcount. This indicates that requests spend much longer waiting after their I/O events have become ready. 

Figure~\ref{fig:synthetic-grpc-resource} shows a similar effect under HTTP/2. The one-CPU configuration increases \batchwait, total proxy overhead, and end-to-end request latency, and it also produces a much wider tail distribution. We also observe a higher total \streamcount under the one-CPU configuration, which is consistent with the increase in wait time.
We also observe the same trend when limiting proxies' CPU usage in the Hotel Reservation and Social Network application.
Those results are in Appendix~\ref{a:hotel-results} and ~\ref{a:social-results}.

Overall, enforcing CPU throttling reduces the CPU time available to these workers and limits their effective parallelism.
As a result, worker threads wait longer to be scheduled and streams and I/O events spend more time waiting before they are scheduled and processed.
This increases both median overhead and significantly increases tail latency. 
We observe that proxies' CPU use is bursty, and during bursts proxies are more likely to trigger CPU throttling.
Avoiding CPU throttling and sharing CPU resources between service proxies and application containers supports equivalent offered load with lower latency.

\subsection{Proxy Number and Placement}

\input{figs/ambient-mesh}


We measure the impact of proxy placement using Ambient Mesh~\cite{ambient-mesh}, which supports configuring a variable number of proxies for an application.
Figure~\ref{fig:hotel-ambient-e2e} shows end-to-end performance results for three Ambient Mesh configurations: one proxy per pod (analogous to Istio) (Ambient-p), one proxy per machine (analogous to Cilium~\cite{cilium}) (Ambient-4), and one proxy per cluster (Ambient-1)).
The results reveal clear performance differences among the four configurations. Ambient-4 and Ambient-p achieve similar performance, whereas Ambient-1 performs worse. 

A natural hypothesis from this observation is that fewer proxies cannot scale to handle more offered load.
We attempted to dig deeper to evaluate this hypothesis using \sys: Figure~\ref{fig:hotel-ambient-comp} shows \sys's instrumentation at $6,00$ Req/s of offered load, where we observe a clear difference between the performance of Ambient-1 and other configurations. 
Interestingly, \batchwait in Ambient-1 increases only slightly; instead, most of the increase in overhead comes from \epollwait. 
This helps explain why Ambient-1 performs worse than the other configurations; 
we suspect that this is due to Ambient Mesh's use of the TLS-only ztunnel~\cite{ztunnel} proxy.
Overall, this result shows that centralizing proxy design does not help reduce latency.

\section{Mesh Policies} \label{s:rq4}
%
%
One key advantage of service meshes lies in the ability to enforce diverse Layer~7 (L7) policies through proxy configuration, such as custom routing rules and L7 filters.
For example, Alibaba observed that ``80\%--95\% of service mesh users need L7 functions''~\cite{canal-mesh}.
These policies enable fine-grained control over network behavior, supporting HTTP-level observability, performance-aware load balancing, and traffic regulation via rate limiting.
Of course, these policies require parsing HTTP headers.

\begin{figure}[t]
    \centering
    \includegraphics[width=\linewidth]{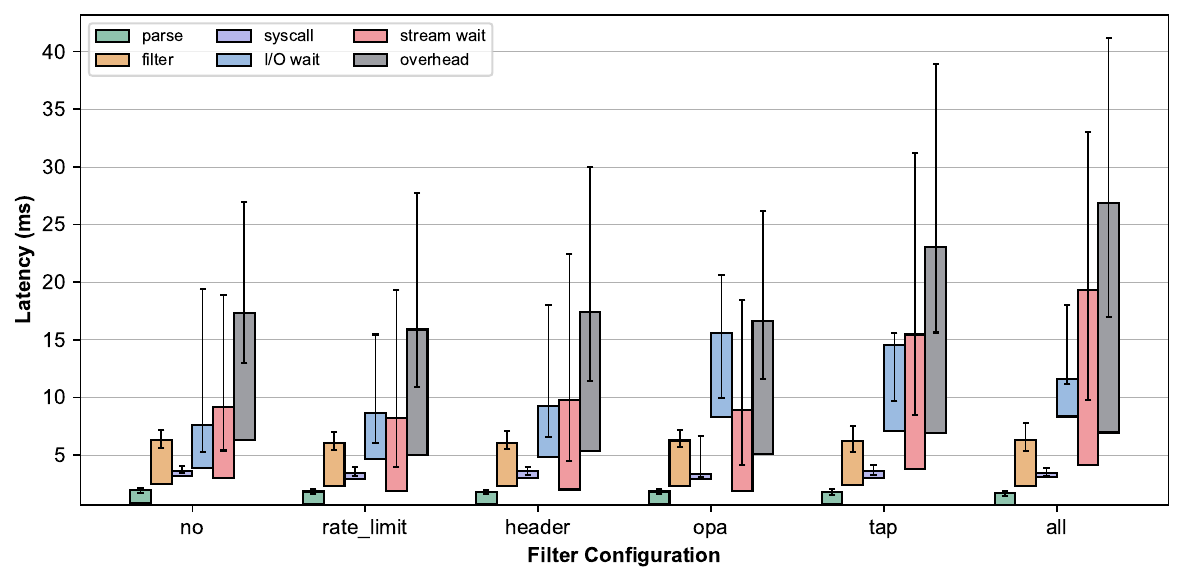}
    \caption{Service mesh processing phase distributions for different custom L7 filters.}
    \label{fig:hotel-filter}
\end{figure}

Figure~\ref{fig:hotel-filter} shows the service mesh processing phase contributions for $6$ configurations of custom L7 filters: no custom filters (note that Envoy still executes standard filters in this case), then, in turn, Rate Limiting, adding a custom header, performing request authentication (OPA~\cite{opa}), and request logging (also referred to as a ``Tap'' filter). 
Finally, we evaluate a configuration with all four custom filters enabled at once. For all configurations, we run the Hotel Reservation application with $400$ Req/s of offered load.

We observe that overall request time increases depending on the filter type. The Tap filter is the most expensive, causing median request latency to increase from $31.1$ms to $42.5$ms ($1.73\times$).
Meanwhile, the rate limiting filter has no effect on median latency with $30.5$ms ($0.98\times$).

Surprisingly, the instrumented Filter phase does not account for the increase in latency. The Tap filter configuration has a median filter execution latency ($5.26$ms) comparable to the configuration without custom filters ($5.64$ms).
Indeed, this filter (and most such filters) introduce only limited logic such as conditional checks or minor metadata operations.
Instead, our instrumentation with \sys instead shows Wait time increasing, suggesting that the Tap filter's resource overheads come not from processing in the service proxy, but rather consumption of shared system resources such as IO bandwidth.

\section{Mitigations}\label{s:mitigation}

Given our measurements with \sys, we next ask whether simple changes to service mesh processing elements can mitigate the latency overheads our experiments reveal.
We consider three mitigations:
\begin{enumerate}[itemsep=0pt, topsep=0pt]
    \item \textbf{Patch Envoy (\S\ref{s:mitigation:patchenvoy}).} Since our measurements reveal wait time as a significant source of overhead, we explore the effectiveness of a small patch to Envoy's source.
    \item \textbf{Use a different proxy (\S\ref{s:rq2}).} We evaluate the impact of using Linkerd~\cite{linkerd} instead of Envoy.
    \item \textbf{Patch the application (\S\ref{s:mitigation:app}).} We show that modifying the application's connection pool size reduces wait time.
\end{enumerate}

\subsection{Patch Envoy}\label{s:mitigation:patchenvoy}

%
%
%
Recall from \S\ref{s:rq1} that both \epollwait and \batchwait increase with \streamcount.
While we expect that \batchwait will increase with \streamcount based on the definition of \batchwait, the cause of \epollwait's increase is less clear, since 
the number of streams multiplexed on an HTTP/2 connection does not directly increase the number of arriving I/O events. 
%
\sys helps explain this behavior, showing that the increase is related to Envoy's event-handling policy. 
Envoy workers use an event-driven execution model. When a file descriptor becomes ready, it triggers a read or write callback, and these callbacks are executed by the assigned worker. 
However, the worker does not guarantee that a ready write callback is processed first. 
Even when a write is already ready, the worker may process a read callback before it. 
If this read callback contains many requests, the ready write is delayed, which increases the measured \epollwait.

We therefore consider a simple one-line patch that writes each stream to the upstream connection immediately. 
In principle, this patch can reduce not only \epollwait, by avoiding the delay described above, but also \batchwait. 
Envoy normally performs the corresponding upstream write only after processing multiple requests from the same read batch. 
Therefore, even if one request finishes processing first, it may still wait for later requests in the same batch to be processed. 
Our patch triggers the corresponding upstream write immediately after each request is processed, rather than waiting until the entire read batch has completed.

\input{figs/patched-envoy}

We implement this one-line patch in Envoy and evaluate it using the Hotel Reservation application. 
Figure~\ref{fig:hotel-e2e-patched} shows the effect of the patch, which reduces median latency by $12.5\%$ at a low offered load of $200$~Req/s and by $21\%$ at a higher offered load of $700$~Req/s.
To confirm that the patch has the expected effect, we show in Figure~\ref{fig:hotel-patched-comp-latency} that the patch also reduces both \epollwait and \batchwait, as well as the tail of the \streamcount distribution. 
When a worker is busy, requests continue to accumulate in the socket buffer, which increases the number of streams in later batches. By writing requests earlier, the patch reduces this accumulation.

Although this patch increases the frequency of system calls, it still provides a clear latency benefit for this application. This example shows that the wait time measured by \sys can not only explain service mesh latency, but also guide system optimizations. 
More importantly, it shows that service mesh latency can be strongly affected by how a proxy schedules concurrent requests and ready events. In the next section, we study how different proxy scheduling designs affect latency.

\subsection{Change Proxy Implementations} \label{s:rq2}



Envoy is a general-purpose proxy that provides a rich set of configurable network filters. It uses an event-driven C++ architecture in which each worker processes I/O events and the streams produced by each event sequentially. 
In contrast, Linkerd is a service-mesh-specific proxy with a narrower feature set and a lightweight design~\cite{why-linkerd}. Built on an asynchronous Rust runtime~\cite{tokio-rs}, Linkerd represents request processing as asynchronous tasks distributed among workers.
So, this subsection measures whether using Linkerd is an effective mitigation for service mesh latency overheads.

Figure~\ref{fig:synthetic-e2e} compares the end-to-end latency with the synthetic application with HTTP/2 protocol when using Envoy and Linkerd. 
We observe the same trend with the Hotel Reservation application.
We configure comparable service mesh policies for both proxies, though we note that Envoy supports custom filters and Linkerd does not.
We only report HTTP/2 protocol results because by default, Linkerd upgrades all HTTP/1.1 connections to HTTP/2. 
Linkerd achieves lower p50 and p99 request latencies than Envoy. 
We use \sys to trace Linkerd while increasing the offered load from $500$ to $3,000$~Req/s. 
\sys measures \batchwait using the same semantics for both Envoy and Linkerd. 
While Linkerd can also experience \epollwait, 
measuring this interval would require instrumenting and correlating events inside the Tokio runtime, which our current implementation of \sys does not provide. 
As a result, the stage-level comparison only reports \batchwait for both proxies. 

\input{figs/synthetic-grpc-linkerd-comp}
    
The results in Figure~\ref{fig:synthetic-grpc-linkerd-component} exhibit the same qualitative trend as Figure~\ref{fig:synthetic-grpc-load-comp-latency}: the time spent on parse and filter stages remains relatively stable, whereas \batchwait increases with offered load. 
After the offered load goes beyond $2,500$~Req/s, the \batchwait increases sharply compared to offered load at $1,000$~Req/s. 
The median stream-wait time increases from $2.24$ms to $12.23$ms ($5.46\times$). The tail stream-wait time increases from $4.46$ms to $28.46$ms ($6.38\times$).
This result shows that Linkerd does not eliminate wait time entirely; its impact remains significant at high offered loads.

\input{figs/envoy-linkerd-comparison}

Figure~\ref{fig:envoy_linkerd_comparison} reports the measured stage latencies, total service mesh overhead, and mesh-overhead ratio for Envoy and Linkerd at $500$ Req/s. 
For each request, we calculate the mesh-overhead ratio as its measured proxy overhead divided by its end-to-end request latency, and then report the percentiles of these per-request ratios. 
Overall, Linkerd spends less time in the parse and filter stages.

The difference in median mesh-overhead ratio between the two proxies is relatively small. 
Envoy's p50 ratio is $1.63\times$ that of Linkerd. 
However, the difference is more significant at the tail. 
At p95, Envoy's mesh overhead accounts for approximately $76.2\%$ of the request latency, while the value for Linkerd is approximately $45.6\%$.
Envoy also has higher tail end-to-end latency and higher tail stream wait. 
These results show that the service mesh contributes more to the tail latency when using Envoy than when using Linkerd.

We further compare the \batchwait time of the two proxies to understand this difference. 
Envoy has a slightly higher median stream wait than Linkerd, increasing from $2.85$ms in Linkerd to $3.99$ms in Envoy ($1.40\times$). 
The gap becomes much larger at the tail: Envoy's p95 stream wait reaches $13.48$ms, compared with $4.85$ms for Linkerd ($2.78\times$). 

We note differences in Envoy and Linkerd's request processing that help explain this result.
In Envoy, one read event may introduce multiple streams to the same worker, and Envoy processes these streams sequentially. 
Therefore, requests near the end of a large batch need to wait for the requests before them, which can result in a high tail \batchwait. 
Linkerd's asynchronous task model may distribute request processing more gradually over time. 
This scheduling model may reduce the frequency with which a single large batch occupies a worker and delays other ready streams.

\subsection{Patch the Application}\label{s:mitigation:app}
When instrumenting the Hotel Reservation application, we observed that at most three of Envoy's worker threads were actively processing requests, even with more sufficient CPU resources and configured workers.
We investigated the cause of this thread imbalance and found that Hotel Reservation's \texttt{search} service only maintains three persistent connections, one for each of the services (\texttt{frontend}, \texttt{geo}, and \texttt{rate}) it communicates with.
Inspecting Envoy reveals that its load balancing of requests across workers only works at the connection level. 
Since Hotel Reservation uses gRPC~\cite{grpc} over HTTP/2 for all inter-microservice communication, it multiplexes requests onto one connection.
This causes load imbalance across Envoy's worker threads.
Further, since Envoy uses \texttt{SO\_REUSEPORT} by default \cite{envoylistenerconfig}, which hashes connections' 4-tuples to assign them to worker threads, at least two of these three connections are likely to be assigned to the same worker, causing even greater imbalance.

\input{figs/connection-pool}

We show in \S\ref{s:load-imbalance} that as the distribution of requests across connections becomes more skewed, Envoy's end-to-end request latency increases based on the offered load at the worker with the most requests to handle, rather than the overall load.
To mitigate this issue, we increase the number of connections the \texttt{search} microservice used from 1 to 4 per downstream microservice.
This required only a 10-line patch to the Hotel Reservation application's \texttt{search} microservice logic.

Figure~\ref{fig:connection-pool} shows the result. 
We find that the default configuration (having 1 connection between services) suffers from both a lower maximum throughput ($950$ Req/s vs $1,080$ Req/s for the patched application) and $3\times$ higher latency at an offered load of $900$ Req/s.
The error bars show the 95\% confidence interval over 10 trials.
Note that as the system reaches its maximum achievable load, margin of error increases. 
This is because \texttt{SO\_REUSEPORT}'s hashing scheme non-deterministically assigns connections, so in some iterations, all three connections run on the same worker thread.


\subsection{Informing Continuing Research}
Beyond the simple yet effective mitigations we propose, 
our study also suggests new directions for future service mesh configuration and optimization.

\paragrapha{Resource Allocation.}
We find that common Kubernetes CPU throttling configurations inflate wait time, which suggests further work into schedulers that manage resources while allowing for service proxies' bursty processing.

\paragrapha{Connection Handling.}
We find that wait time stems from service proxies' connection handling, so even proxy-based designs can reduce their overhead significantly with commonly known improvements to connection-level load balancing while remaining compatible with existing deployments. 
Finally, although we showed that patching the application can mitigate these issues, this mitigation's effectiveness reveals that the service mesh abstraction is leaky, and further work is required to develop abstractions applications can use to express the network functionality they require.

\section{Conclusion}
Using \sys, an eBPF-based service mesh instrumentation we developed, we measured sources of service proxy latency overheads and found that a previously unreported source of latency overhead, wait time, accounts for a significant portions of the overhead.
While this latency is difficult to identify using aggregated profiling results, it becomes visible because \sys profiles individual request latencies. 
Meanwhile, active processing stages such as \parsestage, \filterstage, and \syscallstage remain fixed, but \epollwait and \batchwait varies with
runtime state and configuration.
%
%
Overall, our results show that rather than jumping to complex optimizations such as hardware offloads or wholesale reimplementation efforts,
even simple changes (a one line patch to Envoy, or a ten line patch to the Hotel Reservation application) can similarly improve performance.

We will publicly release \sys upon publication to aid operators' efforts in instrumenting service mesh overheads in their applications.

\clearpage


\input{refs.bbl}
\clearpage
\appendix
\input{table/hookpoints}

\FloatBarrier
\section{Hotel Reservation} \label{a:hotel-results}
\subsection{Latency Analysis}

\input{figs/hotel-load-fig}

\begin{figure}[H]
    \centering
    \includegraphics[width=0.6\linewidth]{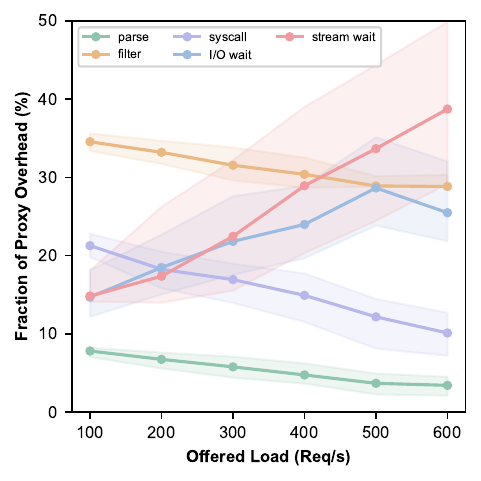}
    \caption{Fraction of service mesh overhead contributed by each proxy processing stage on Hotel Reservation.}
    \label{fig:hotel-overhead-ratio}
\end{figure}

\subsection{Impact of Runtime}

\begin{figure}[H]
    \centering
    \includegraphics[width=1\linewidth]{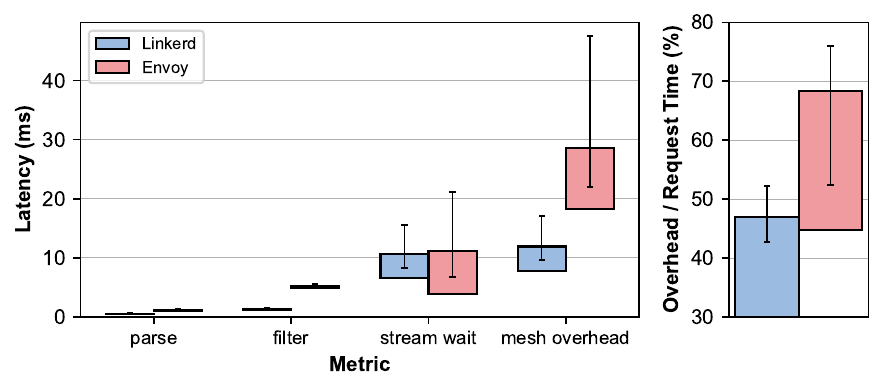}
    \caption{Comparison of service mesh overhead for Envoy and Linkerd under $400$ ~Req/s offered load on Hotel Reservation.}
    \label{fig:hotel-runtime-comp}
\end{figure}

\subsection{Impact of Resource Allocation}

\begin{figure}[H]
    \centering
    \includegraphics[width=1\linewidth]{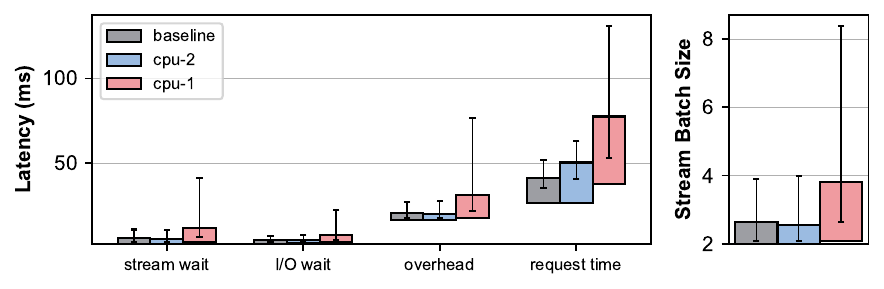}
    \caption{Impact of limiting each Envoy sidecar to one CPU unit and two CPU units at an offered load of $200$~Req/s on Hotel Reservation. The unrestricted configuration is used as the baseline}
    \label{fig:hotel-resource}
\end{figure}

\section{Social Network} \label{a:social-results}

\subsection{Latency Analysis}
\begin{figure}[H]
    \centering
    \includegraphics[width=0.95\linewidth]{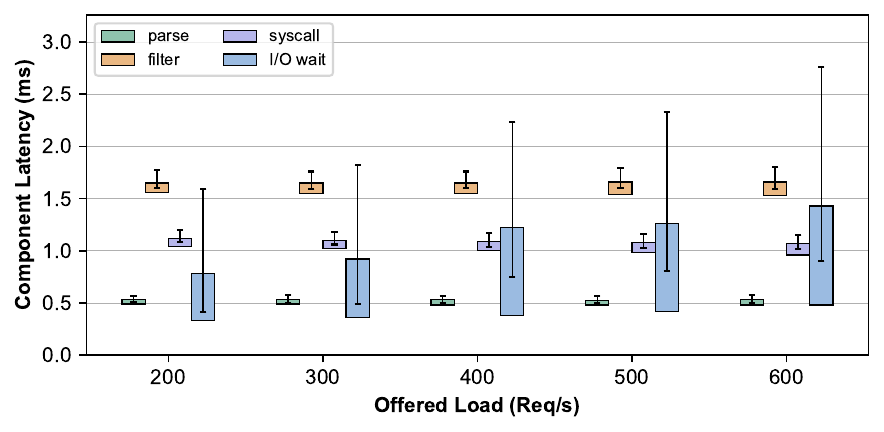}
    \caption{\sys's report of service proxy processing phase duration on Social Network.}
    \label{fig:social-load-comp-latency}
\end{figure}

\begin{figure}[H]
    \centering
    \includegraphics[width=0.6\linewidth]{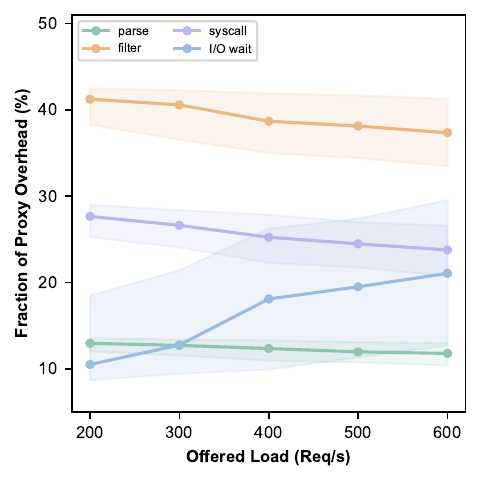}
    \caption{Fraction of service mesh overhead contributed by each proxy processing stage on Social Network.}
    \label{fig:social-overhead-ratio}
\end{figure}

\subsection{Impact of Resource Allocation}

\begin{figure}[H]
    \centering
    \includegraphics[width=0.8\linewidth]{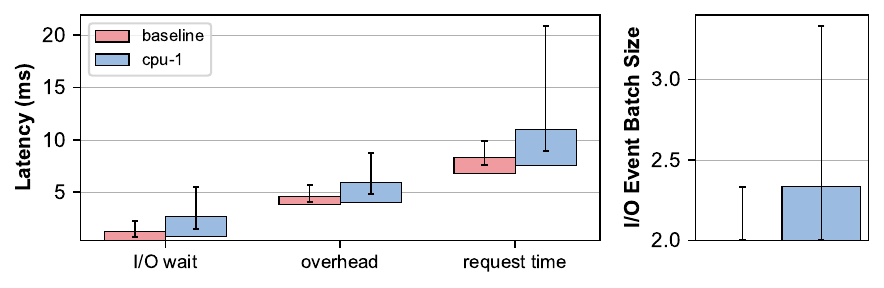}
    \caption{Impact of limiting each Envoy sidecar to one CPU unit at an offered load of $400$~Req/s on Social Network. The unrestricted configuration is used as the baseline}
    \label{fig:social-resource}
\end{figure}

\section{Load Imbalance}\label{s:load-imbalance}

\begin{figure}[H]
    \centering
    \includegraphics[width=1\linewidth]{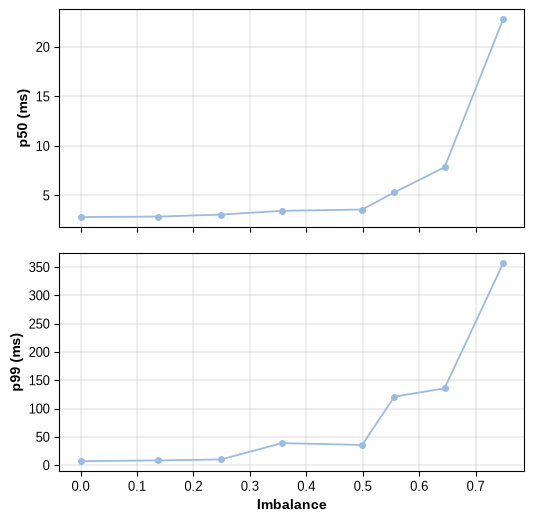}
    \caption{End-to-end latency of HTTP/2 requests on a single synthetic application with Envoy sidecar proxy operating with four worker threads, with varying levels of work sent to each thread and a total offered load of 4500 Req/s.}
    \label{fig:load-imbalance}
\end{figure}

To test how load imbalance among different connections can affect the performance of Envoy, we created an adversarial workload generator that targets work to a Envoy proxy worker thread. To do this, we enabled \texttt{EXACT\_BALANCE} \cite{envoyexactbalance}, which assigns workers connections in a round-robin fashion according to when different connections are established. We sent gRPC requests to the synthetic application via eight workload generators connected in rapid sequence, each configured to send a different offered load. Since Envoy defaulted to having four worker threads, the first and fifth connections were directed to be processed by the proxy's first worker thread. We instrumented the proxy to monitor active work being done by each thread to verify.

Using the adversarial workload generator, we sent requests at a constant total offered load that was high enough to saturate a single worker (4500 Req/s) with differing degrees of imbalance to each worker thread. To calculate the degree of imbalance for a given workload, we used $1- \text{Jain's Fairness Index}$ \cite{jain89}. For example, the most unbalanced workload configuration would be sending nearly all of the requests to a single worker (4494 Req/s or 2247 Req/s per connection) and the minimum amount of requests to every other worker (2 Req/s or 1 Req/s per connection), yielding an imbalance index of 0.749.

We observe that despite the total offered load sent to the application being consistent, due to the fact that the proxy cannot perform load balancing across different connections \cite{envoythreadingmodel}, performance can drastically differ, with requests sent through the least balanced configuration (index 0.749) having a p50 latency over $8\times$ higher and a p99 latency over $51\times$ higher than that of the most balanced (index 0.000). These results show that aggregate offered load alone is insufficient to characterize proxy saturation; rather, the distribution of load across long-lived connections enables the workload directed to a specific Envoy workers to become the bottleneck and therefore strongly affects end-to-end latency.

\end{document}

%% file: table/meshtrek-overhead.tex
\begin{table}[t]
    \centering
    \small
    \caption{Median application and service mesh latency on Hotel Reservation (without tracing) and latency increase with tracing under low load($100$~Req/s), median load($400$~Req/s) and high load($600$~Req/s). As the Syscall phase and Stream Wait phase share the same set of hook points, we omit Syscall phase in the table.}
    \label{tab:probe-overhead}
    \begin{tabular}{llrrrr}
        \toprule
        Phase &
        Probes &
        Load &
        p50 Latency &
        \multicolumn{2}{c}{Latency Increase} \\
        \cmidrule(lr){5-6}
        & & (Req/s) & (ms) & (ms) & (\%) \\
        \midrule

        \multirow{3}{*}{Filter}
        & \multirow{3}{*}{15}
        & 100 & 25.14 & 2.30 & 10.1 \\
        & & 400 & 38.23 & 6.45 & 20.3 \\
        & & 600 & 51.26 & 10.15 & 24.7 \\
        \midrule

        \multirow{3}{*}{Parse}
        & \multirow{3}{*}{10}
        & 100 & 24.70 & 1.86 & 8.1 \\
        & & 400 & 36.02 & 4.24 & 13.3 \\
        & & 600 & 46.20 & 5.09 & 12.4 \\
        \midrule

        \multirow{3}{*}{\makecell{Stream\\ Wait}}
        & \multirow{3}{*}{16}
        & 100 & 25.40 & 2.56 & 11.2 \\
        & & 400 & 38.12 & 6.34 & 19.9 \\
        & & 600 & 48.16 & 7.05 & 17.1 \\
        \midrule

        \multirow{3}{*}{\makecell{I/O\\Wait}}
        & \multirow{3}{*}{11}
        & 100 & 24.86 & 2.02 & 8.8 \\
        & & 400 & 35.87 & 4.09 & 12.9 \\
        & & 600 & 46.43 & 5.32 & 12.9 \\
        \midrule

        \multirow{3}{*}{Full}
        & \multirow{3}{*}{23}
        & 100 & 26.67 & 3.83 & 16.8 \\
        & & 400 & 37.21 & 5.43 & 17.1 \\
        & & 600 & 54.33 & 13.22 & 32.2 \\
        \bottomrule
    \end{tabular}
\end{table}

%% file: figs/full-reduced-comparison.tex
\begin{figure}[t]
    \centering

    \begin{subfigure}{0.49\columnwidth}
        \centering
    \includegraphics[width=\linewidth]{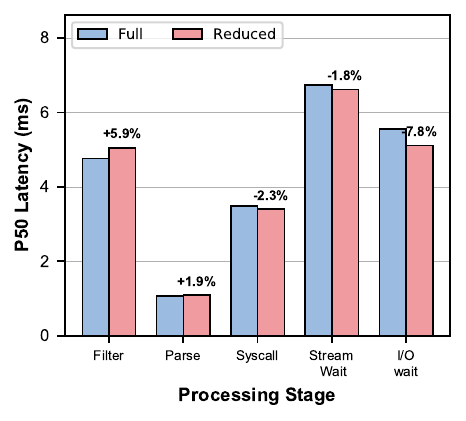}
        \caption{Median component latency}
        \label{fig:full-reduced-p50}
    \end{subfigure}
    \hfill
    \begin{subfigure}{0.49\columnwidth}
        \centering
    \includegraphics[width=\linewidth]{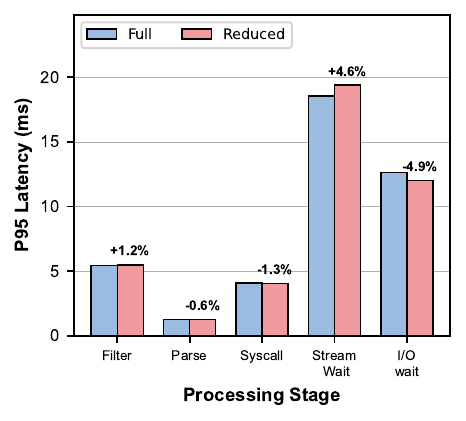}
        \caption{Tail component latency}
        \label{fig:full-reduced-p95}
    \end{subfigure}

    \caption{Comparison between the full MeshTrek implementation and
    the corresponding reduced variants at 400 requests/s.}
    \label{fig:full-reduced}
\end{figure}

%% file: figs/synthetic-e2e-fig.tex
\begin{figure}[t]
    \centering
    \includegraphics[width=\linewidth]{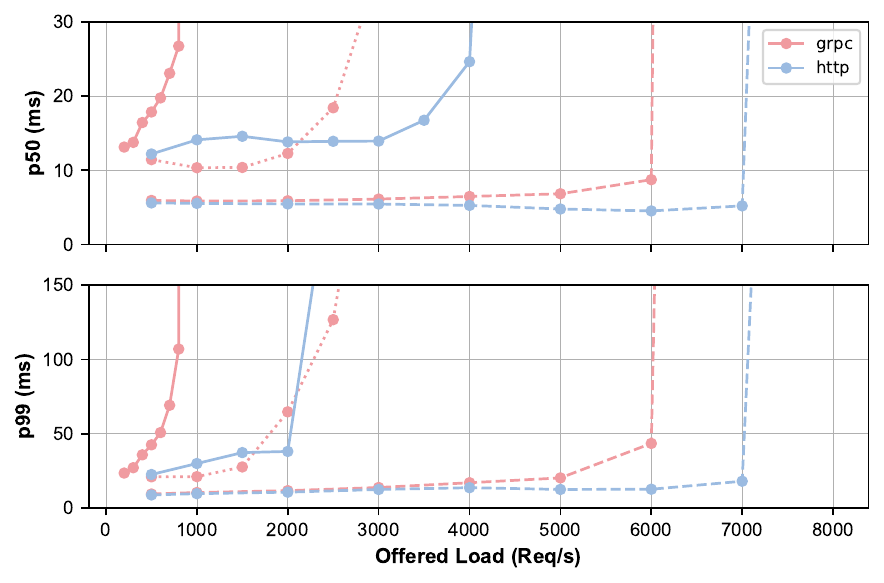}
    \caption{Median (p50) and tail (p99) latency of synthetic applications using HTTP/1.1 and HTTP/2 under different offered loads. Solid lines show the results deployed with Envoy, dotted lines show the results deployed with Linkerd, and dashed lines show the results without a service mesh. }
    \label{fig:synthetic-e2e}
\end{figure}

%% file: figs/synthetic-http-load-fig.tex
\begin{figure}[t]
    \centering

    \begin{subfigure}{\columnwidth}
        \centering
        \includegraphics[width=0.38\textheight]{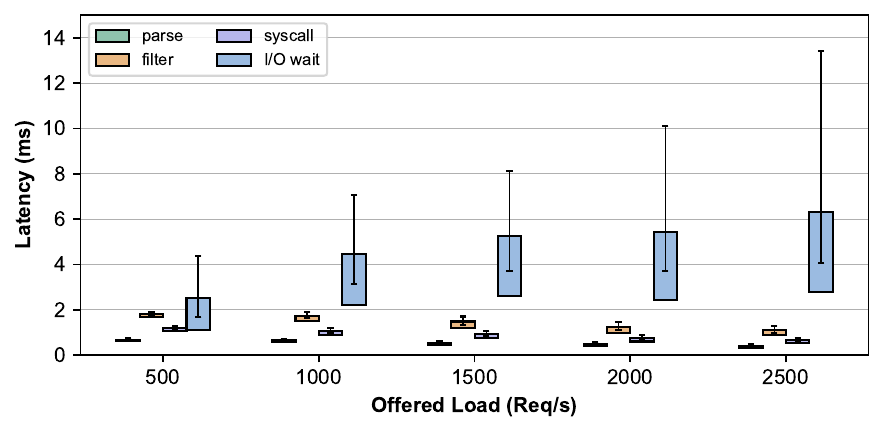}
        \caption{Processing phase duration for synthetic HTTP/1.1. Within each offered-load group, the bars from left to right represent parse, filter, syscall, and I/O wait time.}
        \label{fig:synthetic-http-load-comp-latency}
    \end{subfigure}

    \vspace{0.5em}

    \begin{subfigure}{\columnwidth}
        \centering
        \includegraphics[width=0.38\textheight]{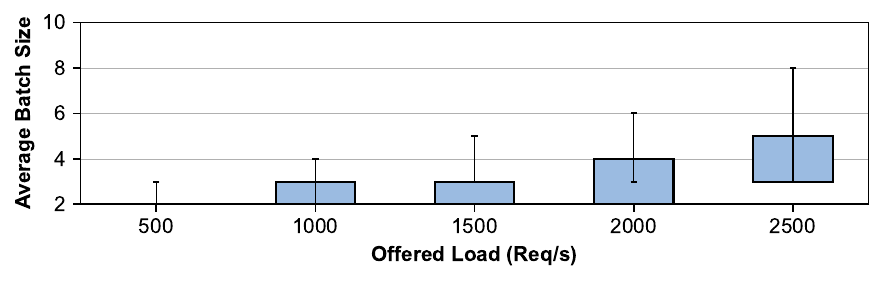}
        \caption{Average I/O batch size for synthetic HTTP/1.1. Each requests contains $4$ sub-requests.}
        \label{fig:synthetic-fd-stream-count}
    \end{subfigure}

    \caption{Processing phase duration and I/O batch size for synthetic HTTP/1.1 under increasing offered load. In each bar, the lower and upper bounds represent the 25th and 75th percentiles. The horizontal line represents the median. The upper error bar extends from the median to the 95th percentile. This representation is used throughout the paper}
    \label{fig:synthetic-http-load-analysis}
\end{figure}

%% file: figs/synthetic-fraction.tex
\begin{figure}[t]
    \centering

    \begin{subfigure}{0.49\columnwidth}
        \centering
    \includegraphics[width=\linewidth]{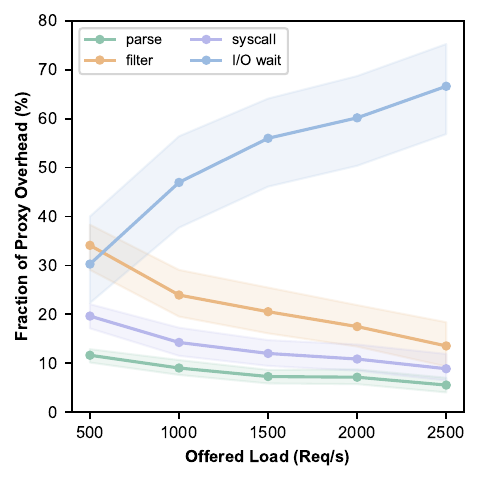}
        \caption{HTTP/1.1}
        \label{fig:synthetic-http-overhead-ratio}
    \end{subfigure}
    \hfill
    \begin{subfigure}{0.49\columnwidth}
        \centering
    \includegraphics[width=\linewidth]{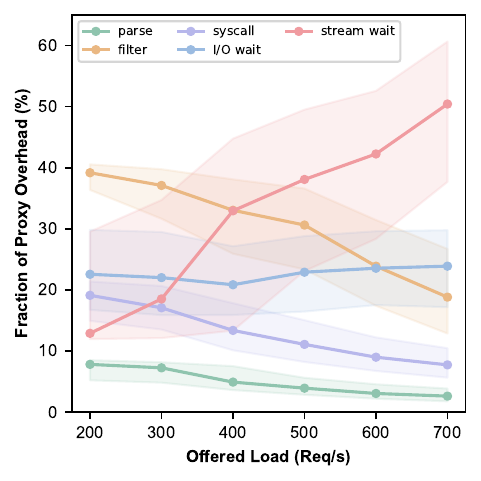}
        \caption{HTTP/2}
        \label{fig:synthetic-grpc-overhead-ratio}
    \end{subfigure}

    \caption{Fraction of service mesh overhead contributed by each proxy processing stage in synthetic application. The shaded area represents the 25th–75th percentile range of the measured fractions.}
    \label{fig:synthetic-fraction}
\end{figure}

%% file: figs/synthetic-grpc-load-fig.tex
\begin{figure}[t]
    \centering

    \begin{subfigure}{\columnwidth}
        \centering
        \includegraphics[width=0.38\textheight]{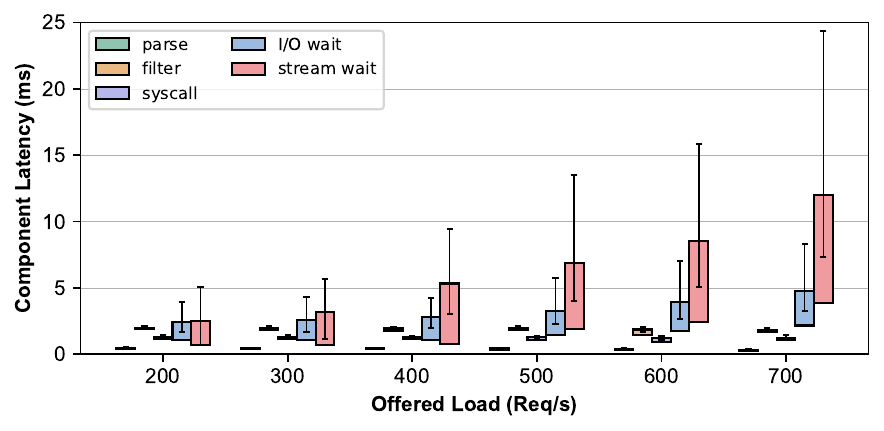}
        \caption{Processing Phase Duration in Synthetic HTTP/2. Within each offered-load group, the bars from left to right represent parse, filter, syscall, I/O wait, and stream wait time.}
        \label{fig:synthetic-grpc-load-comp-latency}
    \end{subfigure}

    \vspace{0.5em}

    \begin{subfigure}{\columnwidth}
        \centering
        \includegraphics[width=0.38\textheight]{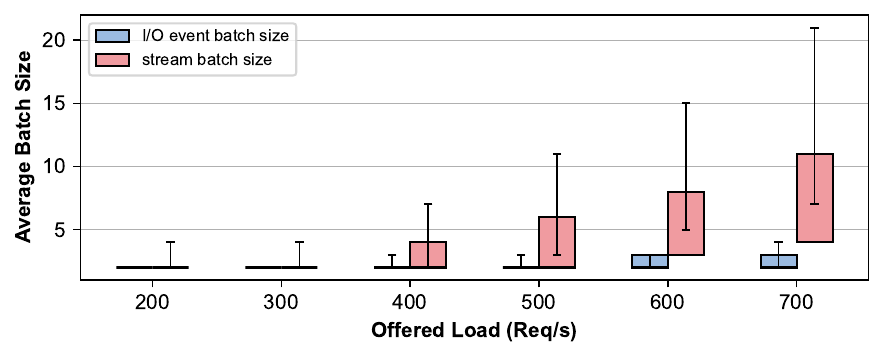}
        \caption{Average I/O event batch size and stream batch for synthetic HTTP/2.}
        \label{fig:synthetic-stream-count}
    \end{subfigure}

    \caption{Processing phase duration and batch size for synthetic HTTP/2 under increasing offered load.}
    \label{fig:synthetic-grpc-load-analysis}
\end{figure}

%% file: table/wait-time-contribution.tex
\begin{table}[t]
\centering
\caption{Wait-time contribution to proxy overhead near p50 and p99 requests.}
\label{tab:wait-percentile-decomposition}
\small
\begin{tabular}{lccc}
\toprule
\multirow{2}{*}{Protocol} & \multirow{2}{*}{Percentile} & \multicolumn{2}{c}{Wait time contribution} \\
\cmidrule(lr){3-4}
 &  & I/O wait & Stream wait \\
\midrule
HTTP/1.1 & p50 & 28.8\% & -- \\
HTTP/1.1 & p99 & 60.6\% & -- \\
HTTP/2   & p50 & 21.2\% & 34.2\% \\
HTTP/2   & p99 & 26.8\% & 61.5\% \\
\bottomrule
\end{tabular}
\end{table}

%% file: figs/synthetic-resource-fig.tex
\begin{figure}[t]
    \centering

    \begin{subfigure}{0.9\columnwidth}
        \centering
        \includegraphics[width=\linewidth]{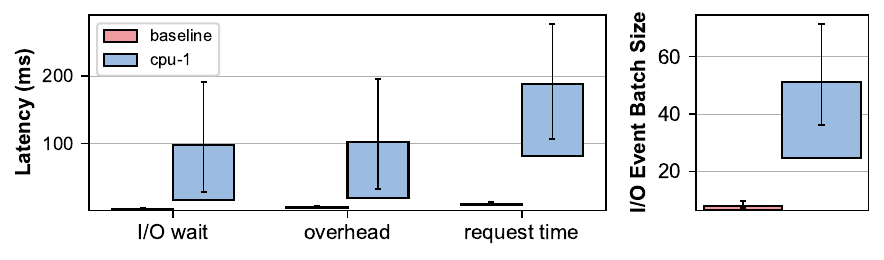}
        \caption{HTTP/1.1}
        \label{fig:synthetic-http-resource}
    \end{subfigure}
    \hfill
    \begin{subfigure}{0.9\columnwidth}
        \centering
        \includegraphics[width=\linewidth]{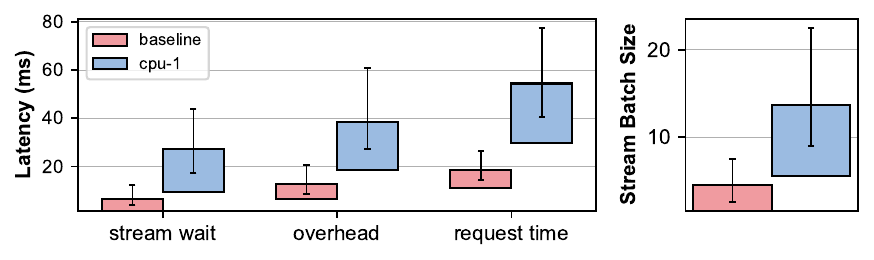}
        \caption{HTTP/2}
        \label{fig:synthetic-grpc-resource}
    \end{subfigure}

    \caption{Impact of limiting each Envoy sidecar to one CPU unit at an offered load of 600~req/s. The unrestricted configuration is used as the baseline.}
    \label{fig:synthetic-resource}
\end{figure}

%% file: figs/ambient-mesh.tex
\begin{figure}[t]
    \centering

    \begin{subfigure}{\columnwidth}
        \centering
        \includegraphics[width=1\textwidth]{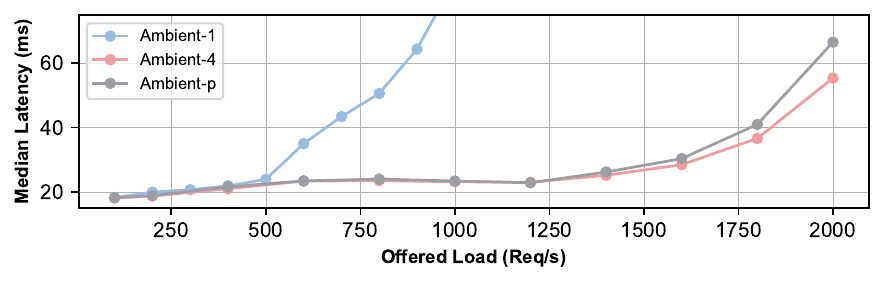}
        \caption{End-to-end results for Ambient Mesh configurations. We schedule the proxy in Ambient-1 to a remote node to ensure it has enough resource to use.}
        \label{fig:hotel-ambient-e2e}
    \end{subfigure}

    \vspace{0.5em}

    \begin{subfigure}{\columnwidth}
        \centering
        \includegraphics[width=1\textwidth]{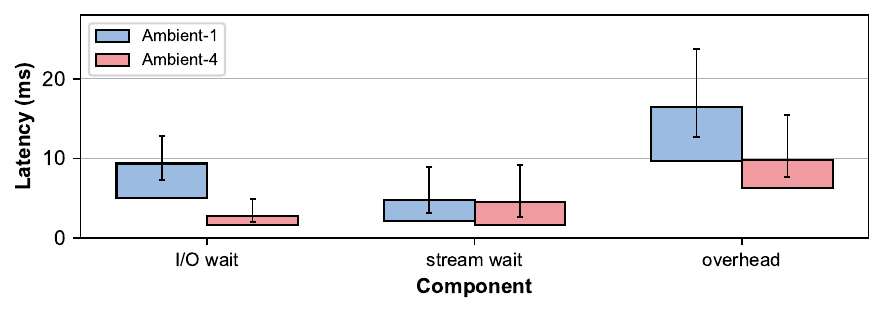}
        \caption{Comparison of service mesh overhead for Ambient-1 and Ambient-4 Configuration.}
        \label{fig:hotel-ambient-comp}
    \end{subfigure}

    \caption{Impact of the proxy number and placement for ambient mesh.}
    \label{fig:synthetic-ambient-analysis}
\end{figure}

%% file: figs/patched-envoy.tex
\begin{figure}[t]
    \centering

    \begin{subfigure}{\columnwidth}
        \centering
        \includegraphics[width=\linewidth]{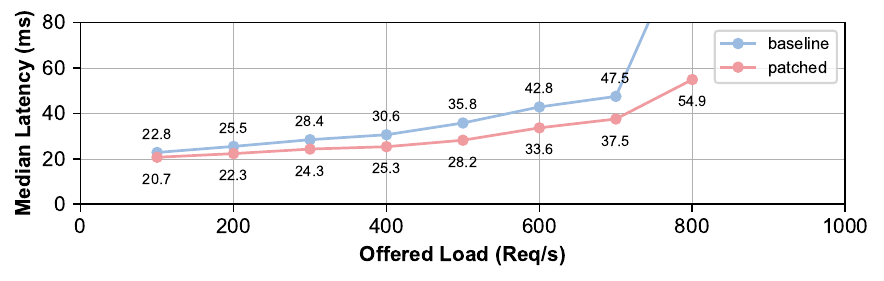}
        \caption{End-to-end median latency on Hotel Reservation.}
        \label{fig:hotel-e2e-patched}
    \end{subfigure}

    \vspace{0.5em}

    \begin{subfigure}{\columnwidth}
        \centering
        \includegraphics[width=\linewidth]{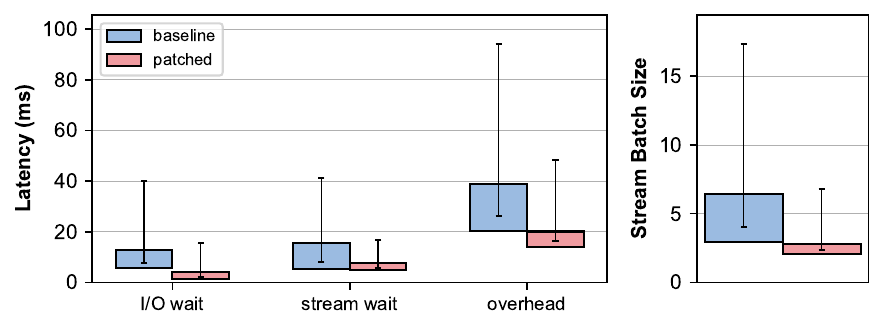}
        \caption{\epollwait, \batchwait, and \streamcount all reduce with the patch.}
        \label{fig:hotel-patched-comp-latency}
    \end{subfigure}
    \caption{A one-line patch reduces Envoy's wait time overhead.}
    \label{fig:patched-Envoy}
\end{figure}

%% file: figs/synthetic-grpc-linkerd-comp.tex
\begin{figure}[t]
    \centering

    \includegraphics[width=0.38\textheight]{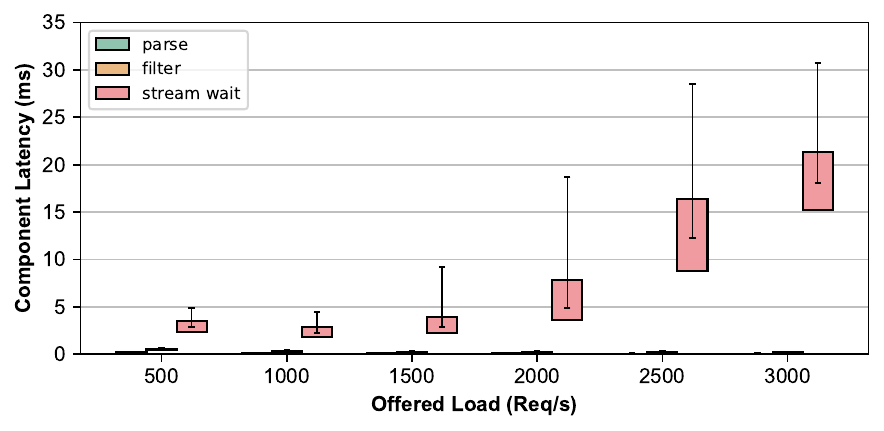}
    
    \caption{Processing phase duration for synthetic HTTP/2 with Linkerd as the sidecar proxy. Within each offered-load group, the bars from left to right represent parse, filter, and stream wait time. The median parse and filter times are approximately 0.18\,ms and 0.5\,ms.}
    \label{fig:synthetic-grpc-linkerd-component}
\end{figure}

%% file: figs/envoy-linkerd-comparison.tex
\begin{figure}[t]
    \centering
    \includegraphics[width=\linewidth]{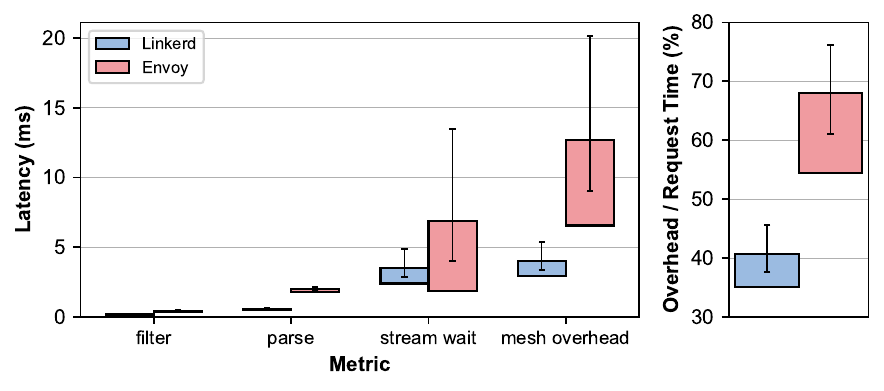}
    \caption{Comparison of service mesh overhead for Envoy and Linkerd under $500$ ~Req/s offered load.}
    \label{fig:envoy_linkerd_comparison}
\end{figure}

%% file: figs/connection-pool.tex
\begin{figure}[t]
    \centering
    \includegraphics[width=\linewidth]{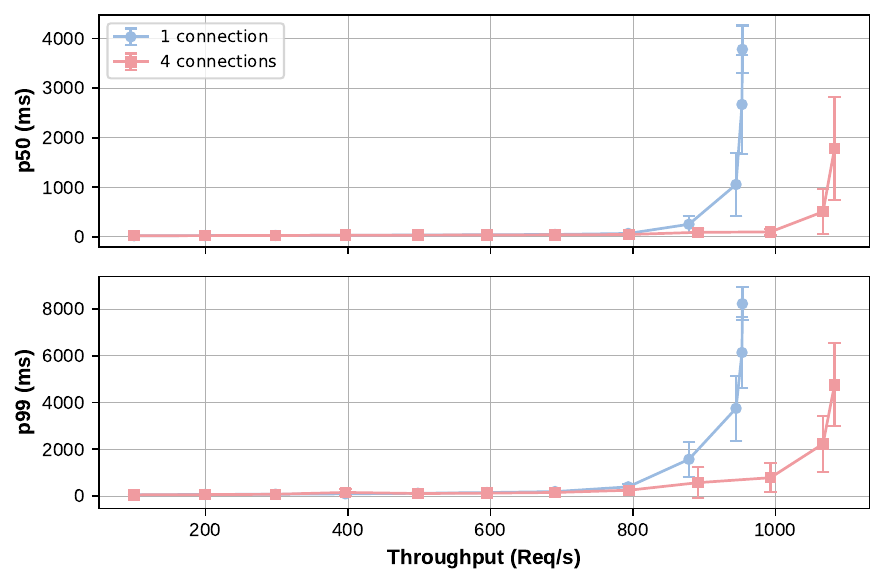}
    \caption{End-to-end p50 and p99 latency on Hotel Reservation with 1 and 4 connections for each downstream search  service.}
    \label{fig:connection-pool}
\end{figure}

%% file: table/hookpoints.tex
\begin{table*}[!htbp]
\section{Hook Points} \label{a:hookpoints}
\vspace{-0.5em}
\centering
\footnotesize
\caption{Hookpoints used by MeshTrek and metadata collected at each probe.}
\label{tab:meshtrek-hookpoints}
\begin{tabular}{p{0.46\textwidth} c c p{0.30\textwidth}}
\toprule
Hookpoint function position & Probe & Granularity & Metadata \\
\midrule

\texttt{do\_epoll\_wait} entry
& kprobe & connection
& \texttt{pid}, \texttt{epfd}, \texttt{events}, \texttt{maxevents}, \texttt{timeout} \\

\texttt{do\_epoll\_wait} return
& kprobe & connection
& \texttt{pid}, \texttt{fd}, \texttt{n\_ready} \\

\texttt{Envoy::Network::ConnectionImpl::}\\
\texttt{hookpointReadStart}
& uprobe & connection
& \texttt{connection\_id}, \texttt{fd}, \texttt{local\_addr}, \texttt{remote\_addr} \\

\texttt{Envoy::Http::Http1::ConnectionImpl::}\\
\texttt{hookpointDispatch}\\
\texttt{Envoy::Http::Http2::ConnectionImpl::}\\
\texttt{hookpointDispatch}
& uprobe & connection
& \texttt{connection\_id} \\

\texttt{Envoy::Http::Http2::ConnectionImpl::}\\
\texttt{Http2Visitor::hookpointOnBeginHeadersForStream}
& uprobe & stream
& \texttt{connection\_id}, \texttt{frame\_id} \\

\texttt{Envoy::Http::ConnectionManagerImpl::}\\
\texttt{ActiveStream::hookpointHeaderFiltersStartReq}
& uprobe & stream
& \texttt{request\_id}, \texttt{hash}, \texttt{connection\_id}, \texttt{stream\_id}, \texttt{protocol} \\

\texttt{Envoy::Http::ConnectionManagerImpl::}\\
\texttt{ActiveStream::hookpointHeaderFiltersEndReq}
& uprobe & stream
& \texttt{connection\_id}, \texttt{stream\_id} \\

\texttt{Envoy::Http::FilterManager::}\\
\texttt{hookpointDataFiltersStartReq}
& uprobe & stream
& \texttt{connection\_id}, \texttt{stream\_id} \\

\texttt{Envoy::Http::ConnectionManagerImpl::}\\
\texttt{ActiveStream::hookpointDataFiltersEndReq}
& uprobe & stream
& \texttt{connection\_id}, \texttt{stream\_id} \\

\texttt{Envoy::Router::UpstreamRequest::}\\
\texttt{hookpointRecordUpstream}
& uprobe & relation
& \texttt{stream\_id}, \texttt{upstream\_connection\_id}, \texttt{downstream\_connection\_id} \\

\texttt{Envoy::Router::UpstreamRequest::}\\
\texttt{hookpointHeaderFiltersStartRespHttp1}\\
\texttt{Envoy::Router::UpstreamCodecFilter::CodecBridge::}\\
\texttt{hookpointHeaderFiltersStartRespHttp2}
& uprobe & stream
& \texttt{stream\_id}, \texttt{upstream\_connection\_id}, \texttt{downstream\_connection\_id}, \texttt{protocol} \\

\texttt{Envoy::Http::ConnectionManagerImpl::}\\
\texttt{ActiveStream::hookpointHeaderFiltersEndResp}
& uprobe & stream
& \texttt{connection\_id}, \texttt{stream\_id} \\

\texttt{Envoy::Http::FilterManager::}\\
\texttt{hookpointXXFiltersStartResp}
& uprobe & stream
& \texttt{connection\_id}, \texttt{stream\_id}, \texttt{type} \\

\texttt{Envoy::Http::ConnectionManagerImpl::}\\
\texttt{ActiveStream::hookpointXXFiltersEndResp}
& uprobe & stream
& \texttt{connection\_id}, \texttt{stream\_id}, \texttt{type} \\

\texttt{Envoy::Http::ConnectionManagerImpl::}\\
\texttt{ActiveStream::hookpointOnCodecEncodeComplete}
& uprobe & stream
& \texttt{connection\_id}, \texttt{stream\_id} \\

\texttt{Envoy::Http::Http1::ConnectionImpl::}\\
\texttt{hookpointDispatchEnd}\\
\texttt{Envoy::Http::Http2::ConnectionImpl::}\\
\texttt{hookpointDispatchEnd}
& uprobe & connection
& \texttt{connection\_id} \\

\texttt{Envoy::Network::ConnectionImpl::}\\
\texttt{hookpointWriteStart}
& uprobe & connection
& \texttt{connection\_id}, \texttt{fd}, \texttt{local\_addr}, \texttt{remote\_addr} \\

\texttt{tcp\_sendmsg} entry/return
& kprobe & connection
& \texttt{pid}, \texttt{connection\_id}, \texttt{sk}, \texttt{msg}, \texttt{size} \\

\bottomrule
\end{tabular}
\end{table*}

%% file: figs/hotel-load-fig.tex
\begin{figure}[H]
    \centering

    \begin{subfigure}{\columnwidth}
        \centering
        \includegraphics[width=0.8\linewidth]{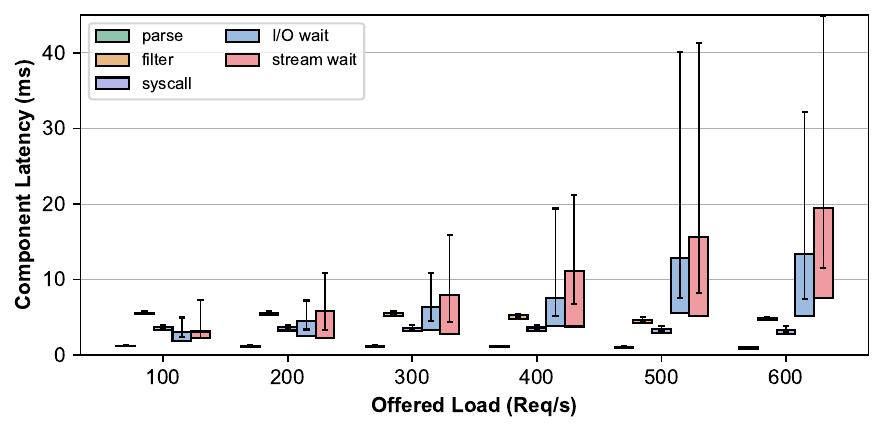}
        \caption{Processing Phase Duration}
        \label{fig:hotel-load-comp-latency}
    \end{subfigure}

    \vspace{0.5em}

    \begin{subfigure}{\columnwidth}
        \centering
        \includegraphics[width=0.8\linewidth]{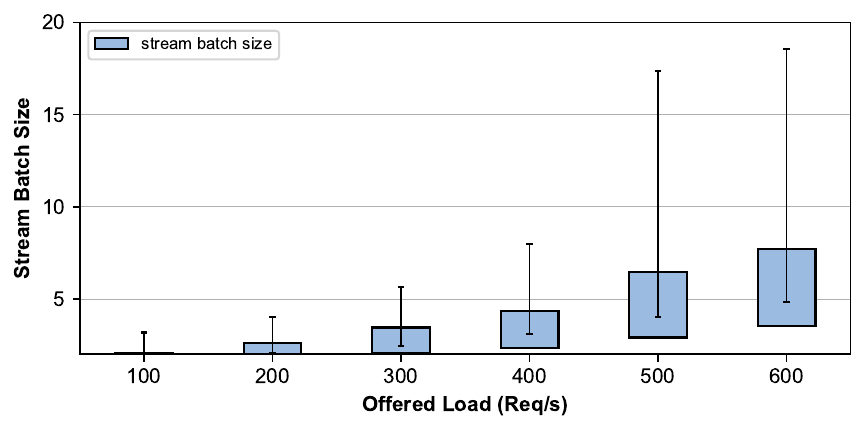}
        \caption{Average Stream Batch Size}
        \label{fig:hotel-load-stream-count}
    \end{subfigure}

    \begin{subfigure}{\columnwidth}
    \centering
    \includegraphics[width=0.8\linewidth]{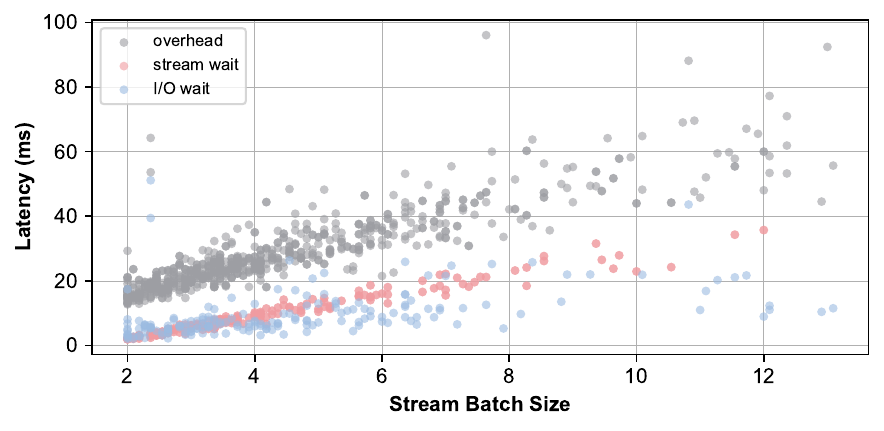}
    \caption{Correlation between \streamcount and service mesh overhead. Each point represents one top-level request collected at $500$~Req/s. The figure shows total overhead added by service mesh, \batchwait, and \epollwait.}
    \label{fig:hotel-stream-count}
    \end{subfigure}

    \caption{\sys's report of service proxy processing phase duration and average stream batch size distributions on Hotel Reservation.}
\end{figure}